\documentclass[review,a4paper,fleqn]{cas-sc}  % for review

\usepackage[authoryear]{natbib}
\usepackage{float}
\usepackage{mathtools}
\usepackage{setspace}
\usepackage{lineno}
\usepackage{epstopdf}
\usepackage{lastpage} % customized last page setting
\AppendGraphicsExtensions{.tiff}

\usepackage{longtable}

\def\tsc#1{\csdef{#1}{\textsc{\lowercase{#1}}\xspace}}
\tsc{WGM}
\tsc{QE}
\tsc{EP}
\tsc{PMS}
\tsc{BEC}
\tsc{DE}
\newcolumntype{L}[1]{>{\raggedright\arraybackslash}p{#1}}
\newcolumntype{T}[1]{>{\raggedright\arraybackslash}m{#1}}
\newcolumntype{P}[1]{>{\centering\arraybackslash}p{#1}}
\newcolumntype{Q}[1]{>{\centering\arraybackslash}m{#1}}

\newcommand{\figref}[1]{Fig.~\ref{#1}}

\newcommand{\eqnref}[1]{Eq.~\eqref{#1}}

\newcommand{\gs}{\ensuremath{g_s}}
\newcommand{\gnot}{\ensuremath{g_0}}
\newcommand{\gone}{\ensuremath{g_1}}

\newcommand{\X}{\ensuremath{\chi}}
\newcommand{\Vcmax}{\ensuremath{V_{\mathrm{cmax}}}}
\newcommand{\Vcmaxst}{\ensuremath{V_{\mathrm{cmax25}}}}

\newcommand{\carbon}{CO$_2$}

\newcommand{\Gone}{\ensuremath{G_1}}
\newcommand{\Gnot}{\ensuremath{G_0}}
\newcommand{\Gveg}{\ensuremath{G_{\mathrm{veg}}}}

\newcommand{\Gs}{\ensuremath{G_s}}
\newcommand{\gm}{\ensuremath{g_m}}

\newcommand{\SWCcrit}{\ensuremath{\theta_{crit}}}

\newcommand{\VPDl}{\ensuremath{\mathrm{VPD}_l}}

\newcommand{\LAItrue}{\ensuremath{\mathrm{LAI}_{\mathrm{true}}}}
\newcommand{\Vcmaxleaf}{\ensuremath{V_{\mathrm{cmax25}}^{\mathrm{leaf}}}}
\newcommand{\Vcmaxeco}{\ensuremath{V_{\mathrm{cmax25}}^{\mathrm{eco}}}}

\newcommand{\SW}{\ensuremath{SW_{\mathrm{in}}}}
\newcommand{\degC}{\ensuremath{\,{}^\circ\mathrm{C}}}

\begin{document}
\let\WriteBookmarks\relax
\setlength{\emergencystretch}{2em}
\hypersetup{pdfauthor={Jisu Han},pdftitle={Global analysis of stomatal and non-stomatal responses to soil water stress at the ecosystem scale}}
\def\floatpagepagefraction{1}
\def\textpagefraction{.001}
\shorttitle{Stomatal or non-stomatal? Global ecosystem responses to soil water stress}
\shortauthors{J. Han et al.}

\title[mode=title]{Global variation in ecosystem-scale stomatal and non-stomatal responses to soil drying}
% Provisional byline from the thesis. Confirm the manuscript author list before submission.
\author[1]{Jisu Han}[orcid=0000-0003-1974-0706]
\ead{jh4147@columbia.edu}
\address[1]{Department of Earth and Environmental Engineering, Columbia University, New York, NY, United States of America}

\author[2]{Weiwei Zhan}[orcid=0000-0002-6561-8042]
\ead{wzhan@stanford.edu}
\address[2]{Department of Earth System Science, Stanford University, Stanford, CA, United States of America}

\author[1,3,4]{Pierre Gentine}[orcid=0000-0002-0845-8345]
\ead{pg2328@columbia.edu}
\address[3]{Center for Learning the Earth with Artificial Intelligence and Physics (LEAP), Columbia University, New York, NY, USA}
\address[4]{École Normale Supérieure – PSL, 45 rue d’Ulm, Paris, France}

\maketitle
\doublespacing

\section*{Abstract}
Soil drying can reduce vegetation conductance through changes in stomatal sensitivity to photosynthesis, apparent photosynthetic capacity, or both. The relative contributions of these pathways across ecosystems remain unclear. We used eddy covariance measurements from 134 sites dominated by C$_3$ vegetation to estimate the stomatal slope parameter (\Gone{}) and apparent maximum carboxylation rate at 25\degC{} (\Vcmaxst{}) to examine global stomatal and non-stomatal drought responses. At the leaf-level, only one-third of sites showed downregulation with soil drying on both traits (joint response) whereas approximately half showed downregulation of only one trait. Non-stomatal downregulation becomes more frequent as upscaled from leaf (56\%) to ecosystem-level (64.2\%) due to additional contributions from structural response to drought. Sites exhibiting stomatal downregulation were drier than sites without such a response, with global drought response patterns further explained by plant functional types and hydroclimate. We provide ecosystem-scale evidence that biomes could exhibit different choices of active drought response pathways to regulate vegetation conductance. Our findings suggest that drought response pathways in land surface models may require site-level calibration and highlight the need to better characterize global patterns in how vegetation conductance responds to soil drying.

\section*{Keywords}
\noindent stomatal conductance, photosynthetic capacity, soil water stress, eddy covariance.

\newpage
\section*{Introduction}
Stomata regulate the exchange of carbon dioxide and water vapor between leaves and the atmosphere. Stomatal responses shape photosynthesis, transpiration, plant growth, and survival \citep{hetherington2003} and link plant water use to land--atmosphere interactions \citep{berry2010}. Representing stomatal conductance (\gs{}) under soil water stress is therefore important for predicting carbon and water fluxes in terrestrial biosphere models \citep{dekauwe2013,rogers2017}.

A widely used semi-empirical model of \gs{} proposed by \citet{medlyn2011} takes the form
\begin{equation}
    g_s = g_0 + 1.6\left(1 + \frac{g_1}{\sqrt{\mathrm{VPD}}}\right)\frac{A_n}{c_s},
    \label{eq:medlyn}
\end{equation}
where \gnot{} and \gone{} are the intercept and slope parameters, respectively, $A_n$ is the net assimilation rate, VPD is the vapor pressure deficit, and $c_s$ is the \carbon{} concentration at the leaf surface. This formulation has been evaluated with leaf- and ecosystem-scale observations \citep{lin2015,knauer2015,franks2017,knauer2018,sloan2023}.

In \eqnref{eq:medlyn}, the slope parameter describes stomatal sensitivity to assimilation and is related to intrinsic water-use efficiency. A decrease in \gone{} reduces conductance at a given assimilation rate and VPD. Conductance can also fall if assimilation declines at a given \gone{}. Non-stomatal limitations on assimilation can arise from changes in Rubisco activity, electron transport, and mesophyll conductance (\gm) to \carbon{} diffusion \citep{flexas2008,flexas2012}. The apparent maximum carboxylation rate (\Vcmax{}) inferred using intercellular \carbon{} concentration reflects both biochemical and mesophyll diffusion limitations \citep{dekauwe2016}. This distinction matters when interpreting estimates from gas exchange and when using those estimates to parameterize land models \citep{sun2014,rogers2017,lai2024}.

Stomatal conductance generally declines under drought \citep{hetherington2003,flexas2002,anderegg2017}. How much of that decline arises from each pathway remains a source of uncertainty in land models \citep{rogers2017,kennedy2019}. Leaf-scale studies \citep{zhou2013,zhou2014,novick2016,sperry2015,drake2017} and ecosystem-scale analyses \citep{keenan2010,gourlezdelamotte2020} show that drought responses vary across species and ecosystems. For example, \citet{dekauwe2015} found variation in the sensitivity of leaf-scale \gone{} along a dryness gradient, while \citet{lin2018} found little response of ecosystem-scale \gone{} (\Gone{}) to soil drying. Other studies attribute much of the decline in assimilation under drought to non-stomatal limitations \citep{wang2018,beauclaire2024}. The prevalence of these strategies across ecosystems and the extent to which leaf-level responses persist at the canopy scale remain open questions.

Here, we use a parsimonious top-down approach \citep{han2026} to estimate ecosystem-scale \Gone{} and \Vcmaxst{} (apparent \Vcmax{} standardized to 25\degC) at 134 eddy covariance sites worldwide. We quantify the direction and strength of stomatal (\Gone{}) and non-stomatal (\Vcmaxst{}) responses to declining soil moisture. We demonstrate that single-trait downregulation (of either \Gone{} or \Vcmaxst{}) is about as common as joint response, with more than one-third of sites showing no decline in \Gone{}. We further examine how \gs{} responses to soil water stress vary with hydroclimate, plant functional type, and scale. This global analysis provides an empirical basis for how land surface models (LSMs) represent stomatal and non-stomatal responses to soil drying.

\section*{Results}
\subsection*{Stomatal and non-stomatal responses}

\begin{figure}[h!]
    \centering
    \includegraphics[width=1\linewidth]{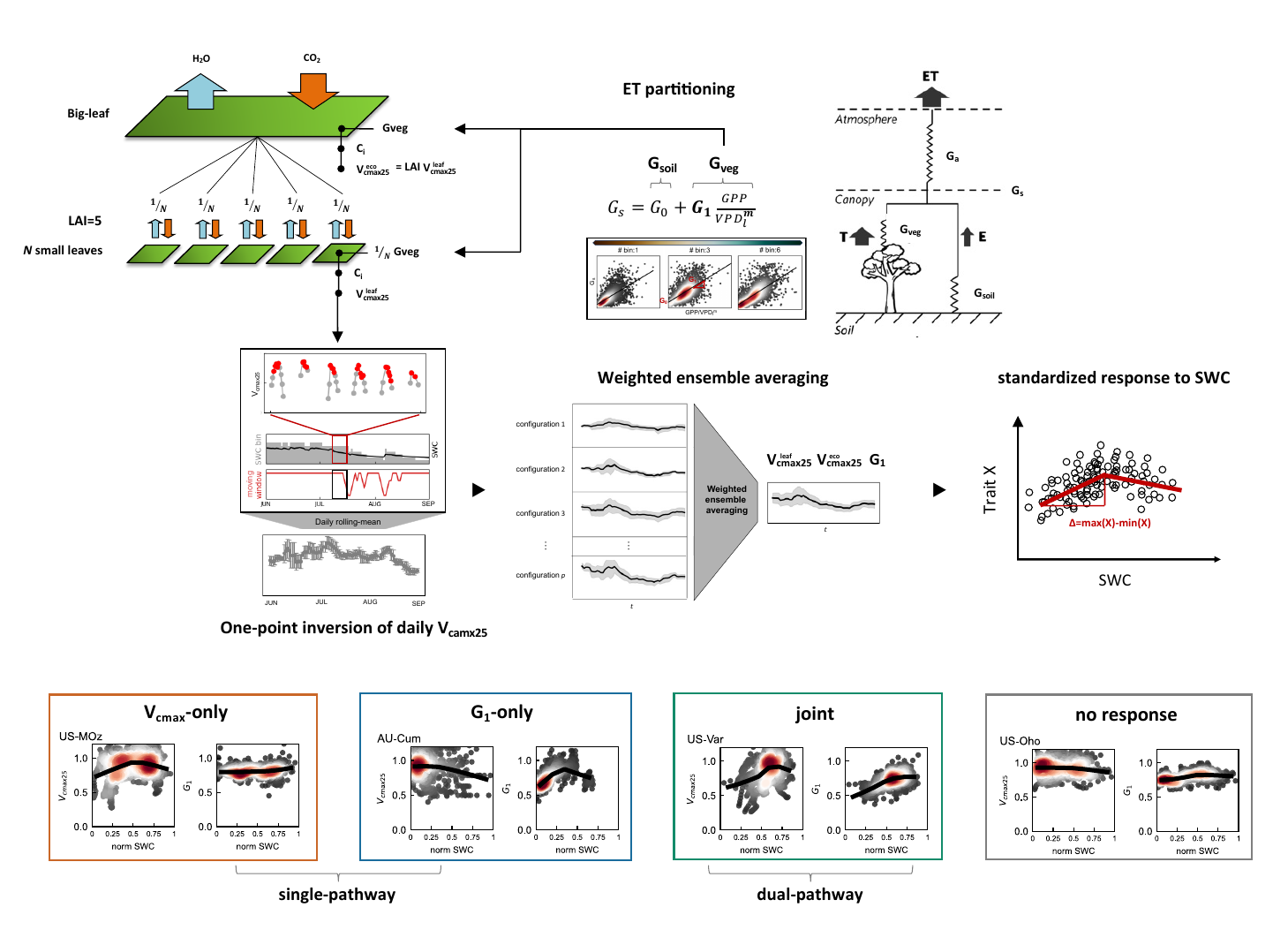}
    \caption{\textbf{Framework for quantifying stomatal and non-stomatal responses to soil drying at the ecosystem scale.} We estimated stomatal (\Gone{}) and non-stomatal (apparent \Vcmaxst{}) traits using a big-leaf approach. First, we partitioned ecosystem conductance from inverted Penman-Monteith equation into soil and vegetation components. We estimated \Gone{} as the slope parameter in the vegetation conductance (\Gveg{}) model within each quantile-based soil water content (SWC) bin to capture variation in \Gone{} with SWC. Under big-leaf approach, ecosystem-level \Vcmaxst{} (\Vcmaxeco) is scaled down to leaf-level (\Vcmaxleaf) by dividing by leaf area index (LAI). Then we aggregated subdaily \Vcmaxst{} estimates to daily values and obtained final estimates of \Vcmaxleaf{}, \Vcmaxeco{}, and \Gone{} using the weighted ensemble framework described by \citet{han2026}. We standardized peak growing-season SWC and trait values within each site and used non-parametric regression to quantify the direction and magnitude of each trait's response to soil drying. At each scale, we classified sites into four response types according to which traits declined as soils dried: \Vcmaxst{}-only (orange box), \Gone{}-only (blue box), joint responses (green box), or no response (neither trait downregulated, gray box). The bottom row shows one representative site for each response type. The schematics illustrating big-leaf \Vcmaxst{} scaling and weighted ensemble averaging were adapted from \citet{han2026}.}
    \label{fig:schematic}
\end{figure}

\begin{figure}[h!]
    \centering
    \includegraphics[width=1\linewidth, keepaspectratio]{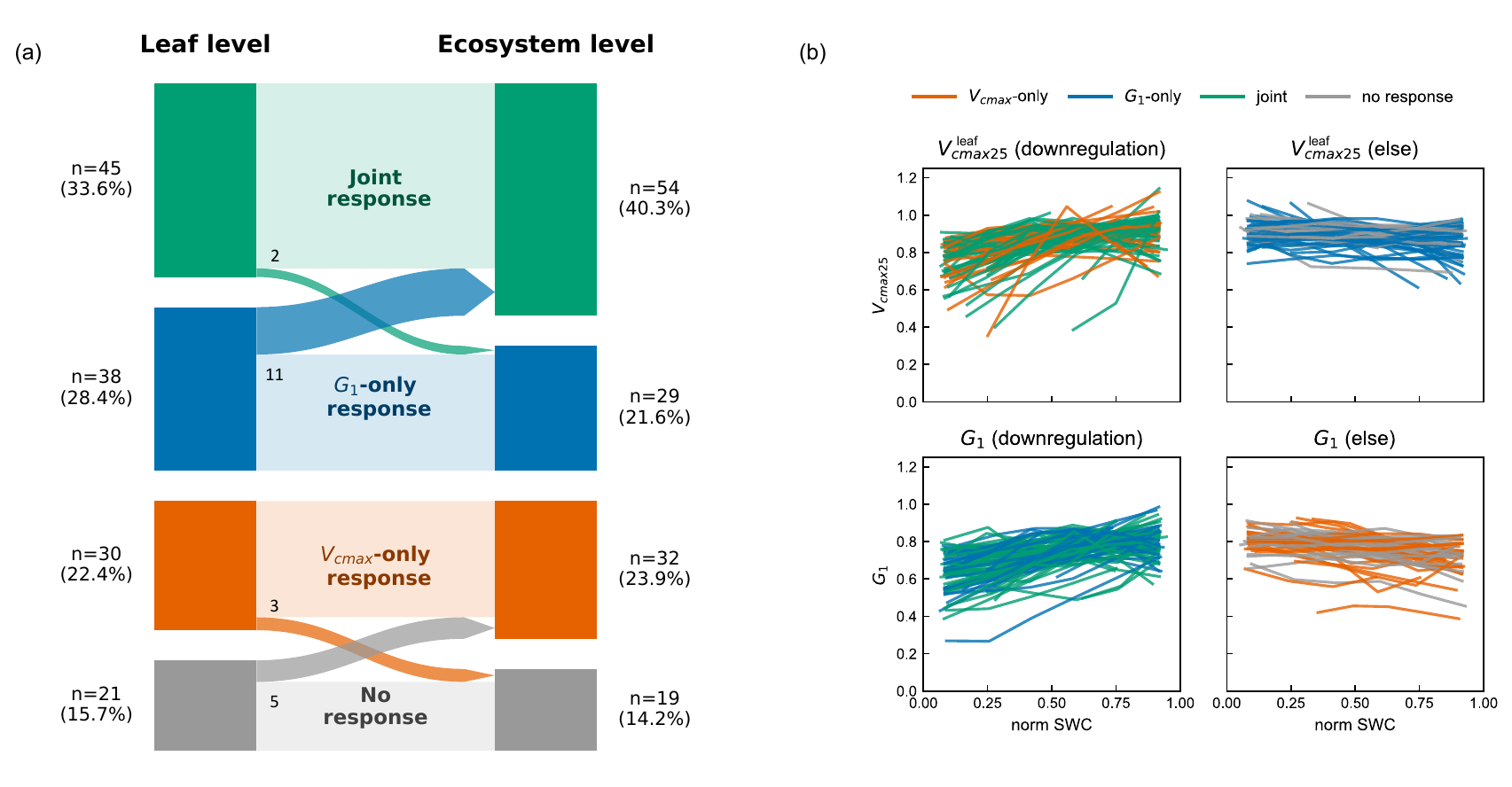}
    \caption{(a) Summary of SWC response strategies of 134 ecosystems at leaf- and ecosystem-level. Colors denote response types: no downregulation (gray), \Gone-only downregulation (blue), \Vcmaxst-only downregulation (orange), and joint response (green). Values indicate the number and proportion of sites in each category. (b) Site-level responses of standardized \Vcmaxleaf{} (top) and \Gone{} (bottom) to standardized SWC. For each trait, SWC response curves are grouped by its response to decreasing SWC; downregulation (left) and flat or upregulation (right). Each curve represents one site and is colored by its leaf-level response class in (a). Norm SWC $\leq 0.5$ indicates water-limited regime and energy-limited regime elsewhere.}
    \label{fig:fig2}
\end{figure}

We classified ecosystem responses to decreasing soil water content (SWC) into four groups \figref{fig:schematic}. These were (1) no response (no downregulation of either \Gone{} or \Vcmaxst{}, gray), (2) \Vcmax{}-only response (single-pathway non-stomatal downregulation, orange), (3) \Gone{}-only response (single-pathway stomatal downregulation, blue), and (4) joint response (dual-pathway downregulation, green). (\figref{fig:fig2}a) At the leaf level, 56\% of sites exhibited non-stomatal downregulation with decreasing SWC, while stomatal downregulation was observed at 62\% of sites. Of the 134 sites, 45 showed joint responses (34\%) and 68 showed single-pathway responses (51\%)--30 showed \Vcmaxst{}-only and 38 showed \Gone{}-only response. Neither trait was downregulated at 21 sites (16\%). At 14 of these sites, a water-limited regime remained unidentified from the evaporative fraction (EF)--SWC analysis.

At the ecosystem level, 54 sites showed joint response, 32 showed \Vcmaxst{}-only response, 29 showed \Gone{}-only response and 19 showed neither (\figref{fig:fig2}a). In total, 21 sites (16\%) changed non-stomatal response class between the two scales. Sixteen sites gained a \Vcmaxst{} response after upscaling, with 11 moving from \Gone{}-only to joint response and five from no response to \Vcmaxst{}-only. Five sites lost a \Vcmaxst{} response, with two moving from joint to \Gone{}-only response and three from \Vcmaxst{}-only to no response. Overall, \Vcmaxst{} downregulation was 8.2 percentage points more common at the ecosystem level (86 of 134 sites) than at the leaf level (75 of 134).

To examine how each trait changed as soils dried, we grouped site-level SWC response curves by whether the trait was downregulated (\figref{fig:fig2}b, Supplementary Information Fig. S3). Where downregulation occurred, leaf \Vcmaxst{} generally declined more steeply below a standardized SWC of 0.5, while \Gone{} commonly declined across both wetter and drier soils. Downregulated \Vcmaxst{} typically declined monotonically or declined after an initial plateau or increase (90.6\% at leaf-level, 87.2\% at ecosystem-level). For \Gone{}, it is notable that 24.1\% of the sites with stomatal downregulation showed a plateau or even increasing \Gone{} as soil drying intensified. Where \Gone{} was not downregulated, it increased as soils dried at 34 sites (25.3\%) and was classified as flat at 17 (12.7\%). Of the 34 increased cases, 22 occurred in the \Vcmaxst{}-only group and 12 in the no-response group. For both traits, curve characteristics showed no clear visual distinction between single- and dual-pathway downregulation.

\subsection*{Geographic patterns in soil water responses}

\begin{figure}[h!]
    \centering
    \includegraphics[width=1\linewidth]{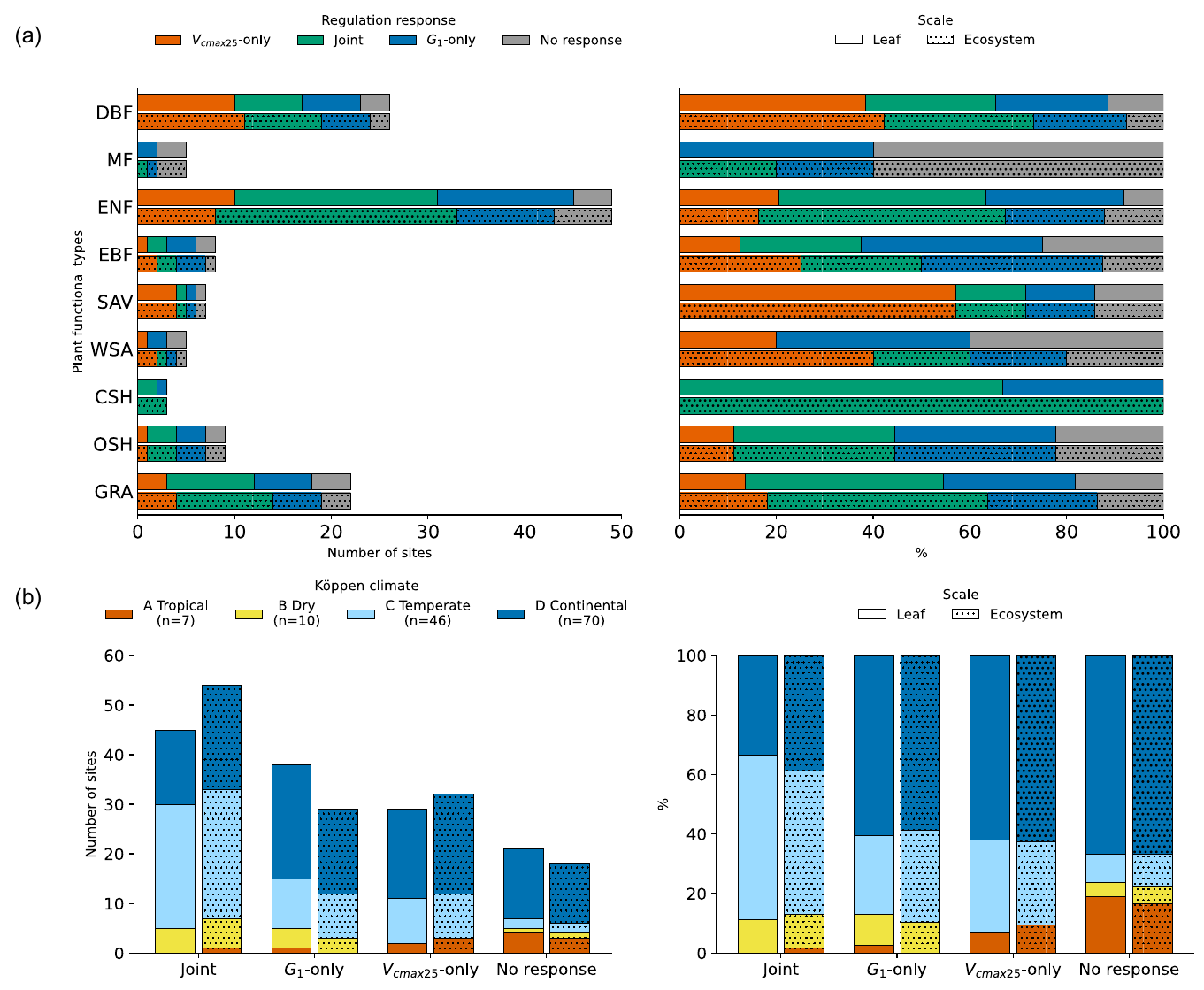}
    \caption{(a) Distribution of soil water content (SWC) response strategies across plant functional types (PFTs). Colors denote \Vcmaxst{}-only downregulation (orange), \Gone{}-only downregulation (blue), joint downregulation (green), and no response (gray). For each PFT, the left panel shows the number of sites in each response class and the right panel shows the percentage of sites in that PFT belonging to each class. (b) Köppen climate composition of each SWC response class. Colors denote climate groups A (tropical, orange, $n=7$), B (dry, yellow, $n=10$), C (temperate, light blue, $n=46$), and D (continental, dark blue, $n=70$). The left panel shows site counts by climate group for each response class and scale. The right panel shows the same counts as percentages of the total number of climate-classified sites in each bar. In both panels, solid and stippled bars denote leaf- and ecosystem-level classifications, respectively.}
    \label{fig:fig3}
\end{figure}

\paragraph{Plant functional types}
SWC response types are strongly structured by plant functional type (PFT). At the leaf level, \Vcmax{}-only responses occur more frequently than the global average (22\%) in deciduous broadleaf forests (DBF, 38\%) and savannas (42\% across savannas, SAV, and woody savannas, WSA), and less frequently in evergreen broadleaf forests (EBF, 12.5\%) (\figref{fig:fig3}a). In contrast, stomatal downregulation (i.e., \Gone{}-only and joint response types) is predominantly observed in evergreen needleleaf forests (ENF, 71\%), closed and open shrublands (CSH and OSH, 75\%), and grasslands (68\%).

The scaling of \Vcmax{} responses from leaf to ecosystem level is also PFT-dependent, particularly in cases where leaf-level \Vcmax{} downregulation diminished after canopy aggregation. Of the five sites exhibiting this attenuation, 60\% were evergreen needleleaf forests (three ENF sites), suggesting that canopy structure and leaf area distribution may modulate the emergent ecosystem response (Fig. S7).

\paragraph{Hydroclimate}
The distribution of SWC response types also varied across Köppen climate classes (\figref{fig:fig3}b). Among the seven tropical sites (class A), no response was the most frequent class at the leaf level (four sites), followed by \Vcmax{}-only (two sites). No tropical site exhibited joint response at the leaf-level. At the ecosystem-level, two sites showed an emergent \Vcmaxeco{} response. AU-DaP shifted from \Gone{}-only to joint response and AU-How from no response to \Vcmax{}-only, leaving no tropical site in the \Gone{}-only class. In arid climates (class B), 9 of 10 sites exhibited stomatal downregulation at both scales, and none exhibited \Vcmax{}-only downregulation at either scale. Joint response was the most frequent response in temperate climates (class C) at both scales (25 (leaf) and 26 (eco) of 46 sites). In continental climates (class D), joint response increased from 15 to 21 of 70 sites with upscaling from leaf to ecosystem.

We used mean daily evaporative fraction (EF) during the growing season (GS) and Dryness index (DI) to evaluate site dryness. At the leaf level, \Vcmax{}-only responses were primarily observed at sites with low-to-moderate aridity, including sites in Europe, the eastern United States, and northern Australia (Fig.S1 and S2).

\begin{figure}[h!]
    \centering
    \includegraphics[width=0.9\linewidth]{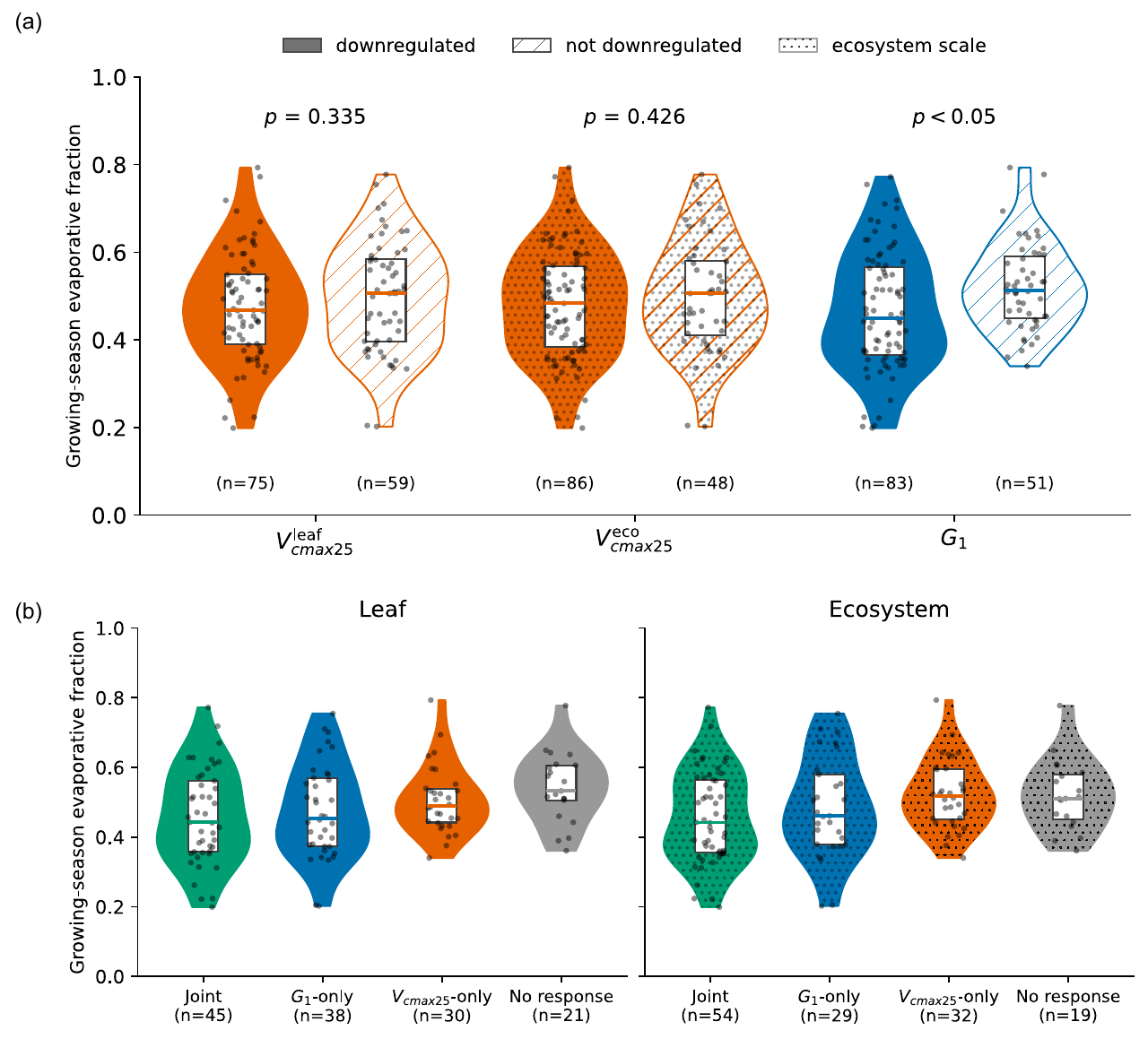}
    \caption{Growing-season evaporative fraction is lower at sites with stomatal downregulation. \textbf{(a)} Comparison of site-mean growing-season evaporative fraction (EF) between sites with and without downregulation of \Vcmaxst{} (orange) or \Gone{} (blue). Solid and diagonally hatched violins denote sites with and without downregulation, respectively. Stippling denotes the ecosystem-scale classification. The \Gone{} comparison is shared across scales. Reported $p$-values are from two-sided Mann--Whitney $U$ tests. \textbf{(b)} Distribution of EF across soil water content response groups at the leaf and ecosystem scales. In both panels, points represent individual sites, white boxes span the interquartile range, and colored lines mark the median.}

    \label{fig:fig4}
\end{figure}

Sites with no downregulation were also common in wet-to-moderately dry environments, whereas \Gone{}-only and joint responses were more prevalent in drier environments. The two driest sites by DI, IL-Yat (DI=12.6) and US-Me1 (DI=10.0), exhibited joint response at both scales, whereas the third driest site, CA-NS3 (DI=9.8) exhibited \Gone{}-only response. Growing-season EF was significantly higher at sites without stomatal downregulation than at sites with stomatal downregulation (two-sided Mann--Whitney $U$ test, $p = 0.0099$, \figref{fig:fig4}a). The higher EF of the \Vcmax{}-only and no-response classes relative to the \Gone{}-only and joint classes is also apparent in \figref{fig:fig4}b. EF did not differ significantly between sites with and without non-stomatal downregulation at either the leaf or ecosystem level ($p = 0.335$ and $p = 0.426$, respectively, \figref{fig:fig4}a).

\subsection*{Comparing the strength of stomatal vs. non-stomatal downregulation}

\begin{figure}[h!]
    \centering
    \includegraphics[width=1\linewidth,height=0.72\textheight,keepaspectratio]{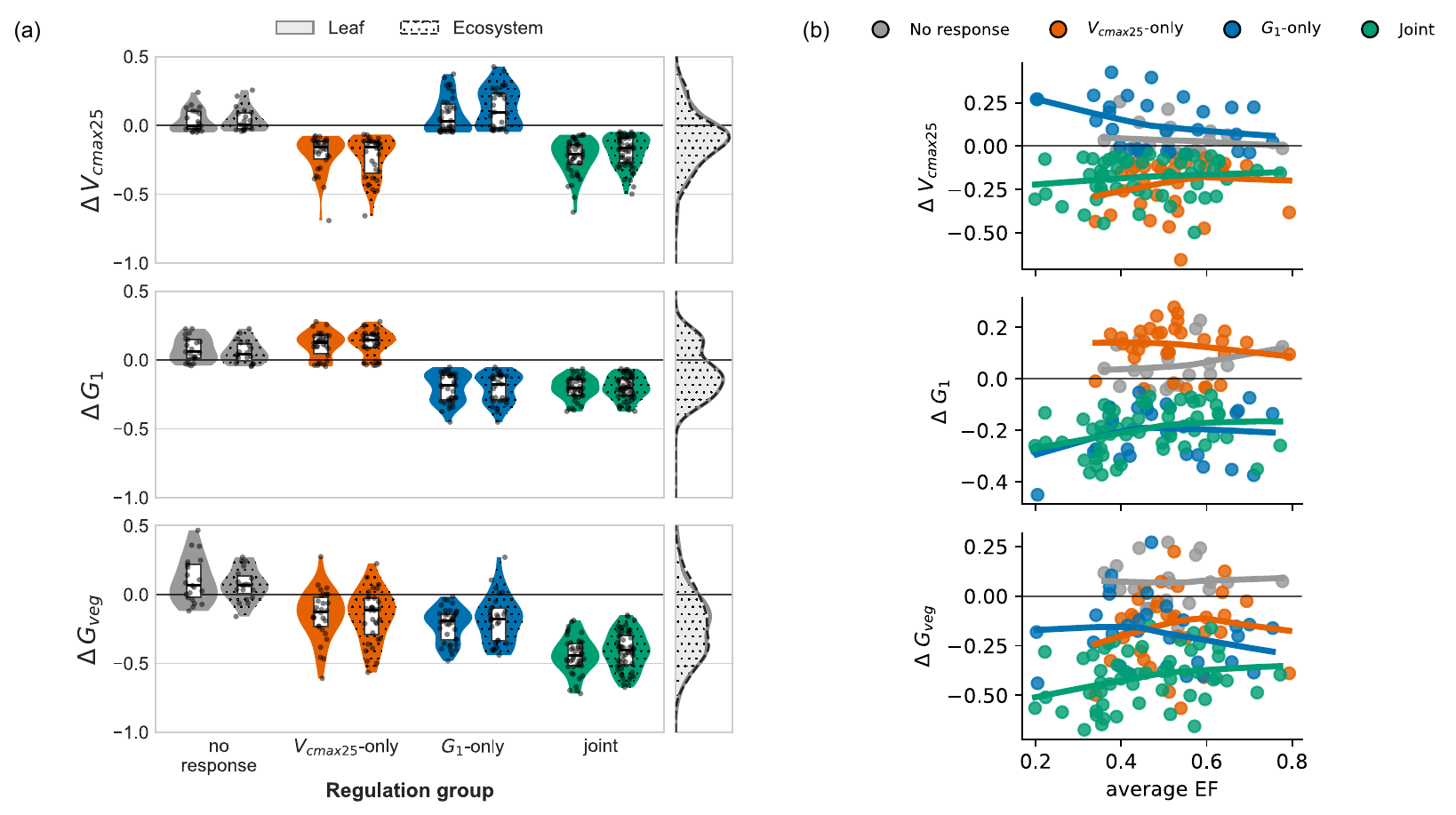}
    \caption{Quantified regulation strength of \Vcmaxst{}, \Gone{}, and total \Gveg{} response across soil water content (SWC) response strategies and their relationship with site-mean evaporative fraction (EF) during the growing season. \textbf{(a)} Distributions of regulation strength for \Vcmaxst{} (top), \Gone{} (middle), and total \Gveg{} response (bottom), grouped by SWC response strategy at each scale. Within each group, left (solid) is leaf-level and right (stippled) is ecosystem-level response. The marginal density plots show the distributions across all 134 sites at the leaf (solid outline) and ecosystem (dashed outline) levels. Positive values indicate upregulation and negative values indicate downregulation. \textbf{(b)} Ecosystem-level regulation strength plotted against site-mean EF, with each point representing an individual site. Colors denote response strategies (gray for no response, green for joint response, blue for \Gone{}-only, and orange for \Vcmaxst{}-only), and solid lines in (b) indicate LOWESS fits for each group.}
    \label{fig:fig5}
\end{figure}

We further examined the strength of stomatal and non-stomatal regulation across the four response types, quantifying how decreases in SWC modulate \Gone{}, \Vcmaxst{}, and, in turn, \Gveg{}. Among sites exhibiting downregulation of the respective trait, the median decline in normalized \Gone{} was 0.197, and the median declines in normalized \Vcmaxst{} were 0.185 at the leaf level and 0.165 at the ecosystem level. For each trait, declines were comparable in magnitude across single-pathway and joint response types (\figref{fig:fig5}a). The magnitude of \Vcmaxst{} downregulation varied between scales at individual sites. Among the 70 sites classified as exhibiting \Vcmaxst{} downregulation at both scales, the decline was larger at the ecosystem scale at 34 sites and smaller at 36 sites (Fig. S5).

The total change in \Gveg{} with soil drying ($\Delta_{\mathrm{tot}}$) differed across response types (\figref{fig:fig5}a). Across all 134 sites, median $\Delta_{\mathrm{tot}}$ was similar at the leaf and ecosystem scales ($-0.217$ and $-0.236$, respectively). Median reductions were largest for joint responses (44.3\% at the leaf level and 40.5\% at the ecosystem level), followed by \Gone{}-only (19.2\% and 17.7\%) and \Vcmaxst{}-only responses (12.8\% and 11.2\%). Reductions exceeding 50\% occurred almost exclusively at sites with joint downregulation (13 of 14 at the leaf-level and 15 of 16 at the ecosystem-level). AU-Ade, a \Vcmaxst{}-only site, was the sole exception at both scales. The net \Gveg{} response to soil drying depends on the combined effects of changes in \Vcmaxst{}, \Gone{}, and $\chi$ (see Methods). By reducing photosynthetic demand for \carbon, a decline in \Vcmaxst{} can indirectly increase $\chi$. Compensating changes in these terms can offset or reverse the decline in conductance. At the ecosystem level, \Gveg{} increased with soil drying at six of 32 \Vcmaxst{}-only sites and five of 29 \Gone{}-only sites, whereas it declined at all 54 sites with joint downregulation. Although sites exhibiting stomatal downregulation had lower growing-season EF (\figref{fig:fig4}a), ecosystem-scale regulation strength ($\Delta\Gone{}$, $\Delta\Vcmaxst{}$, and $\Delta_{\mathrm{tot}}$) showed no significant linear relationship with growing-season EF within any response class (\figref{fig:fig5}b).

\section*{Discussion}
This study provides a global analysis of how ecosystems regulate vegetation conductance as soils dry. Across 134 sites, the joint response was the most common individual class at both the leaf and ecosystem levels (33.6\% and 40.3\%, respectively), while single-pathway downregulation was more frequent than dual-pathway downregulation at the leaf level (50.7\% and 33.6\%, respectively). Yet, reductions in \Gveg{} exceeding 50\% ($\Delta_{\Gveg} < -0.5$) occurred almost exclusively in the joint response class. These findings support a dual-pathway default for LSMs, but with the locally calibrated choice of active pathways for site-level prediction and a-priori knowledge on response patterns across plant functional types and hydroclimatic regimes for global simulations.

The PFT-specific patterns we observed are consistent with differences in leaf anatomical and hydraulic traits governing water and \carbon{} transport. In ENF, shrublands, and grasslands, stomatal control appears to be a key component of the regulation of \Gveg{} under soil water stress. Needleleaf species are commonly associated with a conservative leaf-economic strategy, characterized by long leaf lifespan, high leaf mass per area, and relatively low photosynthetic return per unit biomass \citep{reich2014,onoda2017}. This long-lived, high-investment foliage may favor stronger stomatal control under soil water stress, because preventing excessive water loss and hydraulic damage helps protect tissues that are costly to replace \citep{martin-stpaul2017,choat2018}. In grasses, the absence of secondary xylem and limited stem capacitance constrain hydraulic buffering, while generally shallower rooting profiles than those of trees restrict access to deep water. Together, these traits can couple water transport more closely to near-surface soil moisture and favor rapid stomatal adjustment \citep{rodriguez-iturbe2007}. Shrublands, which are often located in arid environments, similarly exhibit strong stomatal sensitivity consistent with water-conserving strategies \citep{fu2024,scott2015,sun2019}.

In contrast, the prevalence of \Vcmax{}-only responses in deciduous broadleaf forests and savannas suggests a relatively larger role for non-stomatal regulation in these ecosystems. Mesophyll anatomy influences the surface area available for internal \carbon{} diffusion and varies across leaf forms \citep{trueba2022,tomas2013}. A reduction in apparent photosynthetic capacity can thus constrain \Gveg{} without a concomitant decline in \Gone{}. Nutrient availability may also contribute to variation among sites. Joint downregulation was more frequent among sites classified as nutrient-limited than among the remaining sites at both the leaf (44\% versus 30\%) and ecosystem scales (47\% versus 38\%) (Supplementary Fig.6).

The observed upregulation of \Gone{} at 34 sites is consistent with a decrease in intrinsic water-use efficiency (iWUE) at a given vapor pressure deficit. This contrasts with the commonly assumed coordination between stomatal closure and photosynthetic limitation \citep{rogers2017}, but is consistent with earlier observations at both leaf and ecosystem scales \citep{farquhar1980b, grieu1988, keenan2010, manzoni2011, gourlezdelamotte2020}. At 22 of these 34 sites, \Gone{} increased as apparent \Vcmaxst{} declined. This combination is consistent with assimilation declining more strongly than conductance as soils dry, allowing iWUE to decrease even where absolute water loss does not increase.

The association between site dryness and stomatal downregulation has implications for how LSMs apply water stress to photosynthesis and conductance. At wetter sites, an apparent \Vcmaxst{} response alone can reduce assimilation and thereby constrain \Gveg{} through the coupling of stomatal conductance to photosynthesis. Imposing an additional reduction in \Gone{} at such sites could exaggerate the modeled conductance loss. In arid climates, by contrast, nine of the ten sites exhibited stomatal downregulation. The magnitude of that adjustment within response classes showed little systematic variation with site aridity. These findings support using hydroclimate to inform where a stomatal response is likely while allowing the strength of that response to vary among sites experiencing similar climatic conditions.

Canopy structural change provides a further pathway through which soil drying can reduce \Gveg{}. At 16 sites, apparent \Vcmaxst{} declined at the ecosystem level despite the absence of leaf-level non-stomatal downregulation. Under the big-leaf approximation, a reduction in leaf area can decrease photosynthetic capacity per unit ground area even when the capacity of the remaining leaves is maintained. This structural contribution can reinforce stomatal downregulation, as at the 11 sites that shifted from \Gone{}-only to joint responses, or give rise to an ecosystem-scale \Vcmaxst{} response where neither leaf-level trait declined. The combined response yielded a net decline in \Gveg{} at 13 of the 16 sites. Linear scaling by LAI in the big-leaf approximation may obscure leaf-level \Vcmaxst{} responses and overestimate how often these responses emerge at the ecosystem level.

An important limitation is that the apparent \Vcmaxst{} response includes the influence of mesophyll conductance to \carbon{} (\gm{}). A decline in \gm{} reduces the \carbon{} concentration at the chloroplast and can therefore appear as a reduction in carboxylation capacity when photosynthesis is evaluated from intercellular \carbon{}. Partitioning the contributions of mesophyll diffusion and biochemical downregulation to the ecosystem-scale response remains a central uncertainty. Recent work also points to a role for the mesophyll in regulating water loss. In maize leaves, a decline in hydraulic conductance between the mesophyll and the intercellular air spaces was accompanied by vapor undersaturation under moderate water stress, even in the absence of stomatal closure \citep{jain2025}. These findings motivate coupling \carbon{} diffusion to the chloroplast with water transport from the xylem to the evaporating surfaces of the mesophyll in LSMs. Representing the conductance of each pathway separately would allow their joint influence on carbon uptake and water loss during soil drying to be tested.

The distribution of SWC response types from global EC measurements provides an observational constraint for models that partition the effects of soil drying between stomatal sensitivity and apparent photosynthetic capacity. Evaluating these pathways separately would allow LSMs to be tested against both the prevalence of single-pathway responses and the large reductions in vegetation conductance associated with joint downregulation.

% how this can be related to optimality based model? g1 inversely related to iWUE, and optimality model is based on the assumption that WUE (or iWUE) is constant over a period of time. If it posit on carbon-maximization assumption (i.e. omits rate of transpiration from the loss) then it can be theoretically be related to the sensitivity to the cost function (Lagrangian multiplier) being a function of water stress instead of a constant. If Vcmax is used in the loss to account for the cost of maintaining biochemical state \cite{joshi2022}, then ...

%f\section*{Implications for land surface models}
% upregulated g1 (decreased iWUE) under water stress->conventional $\beta$ factor in TBMs would overestimate \carbon{} uptake during water stressed periods. 
% importance of \gm{} parameterization. lack of ecosystem-scale work on how much is coming from true biochemcial downregulation, bottleneck. still, recent evidences that \gm{} may regulate the substomatal humidity to subsaturation under water stress suggests that implementing \gm{} for both carbon and water transport in SPAC (soil-plant-atospehric continuum) is the direction to move forward.

\section*{Methods}
\subsection*{Eddy covariance data}
We used eddy covariance (EC) measurements from FLUXNET2015 \citep{pastorello2020}, AmeriFlux FLUXNET and BASE \citep{baldocchi2024,chu2023}, ICOS \citep{rebmann2018}, and OzFlux \citep{beringer2022}. The 134 sites span a wide range of climate regimes and plant functional types (PFTs). We included only non-cropland ecosystems dominated by C$_3$ vegetation to ensure consistency in photosynthetic parameterization.

We used half-hourly data on net ecosystem exchange (NEE), latent heat flux ($LE$), sensible heat flux ($H$), incoming shortwave radiation (\SW), air temperature, vapor pressure deficit (VPD), and soil water content (SWC). We excluded periods of low turbulence or precipitation and days with insufficient temporal coverage. We retained only daytime observations, defined as those between 05:00 and 20:00 local standard time with $\SW{} \geq 20~\mathrm{W\,m^{-2}}$. For each site, we selected either in situ SWC measurements from the EC dataset or SWC estimates from a bucket-type model \citep{stocker2018}. Supplementary Table S1 lists the sites, source EC datasets, and selected SWC products.

We estimated gross primary productivity (GPP) from NEE using daytime ($\mathrm{GPP}_{DT}$) and nighttime partitioning ($\mathrm{GPP}_{NT}$) methods, which were treated as separate options in the one-point ensemble. The ensemble also included four alternative treatments of surface energy balance closure for $LE$ and $H$. The full formulation and ensemble design are described in \citet{han2026}.

\subsection*{LAI, $f_{\mathrm{plant}}$, and land surface emissivity}
We derived daily leaf area index (LAI) from the 4-day, 500-m MCD15A3H product from the Moderate Resolution Imaging Spectroradiometer (MODIS). Capturing short-term variation in LAI is important because LAI is used to convert \Vcmaxeco{} to \Vcmaxleaf. We denoised the 4-day LAI time series, smoothed it with a centered seven-composite moving average, and linearly interpolated it to daily resolution \citep{han2026}. We defined \LAItrue{} as $\mathrm{LAI}/f_{\mathrm{plant}}$, where $f_{\mathrm{plant}}$ is the mean annual vegetation fraction from the MODIS MOD44B product. We linearly interpolated land surface emissivity from the MODIS MOD21C2 product (8-day, $0.05^\circ$) to daily resolution and used it to estimate radiative surface temperature in the one-point ensemble. See \citet{han2026} for detailed LAI preprocesisng algorithm.

\subsection*{Site dryness metrics and nutrient availability}
We used mean daily evaporative fraction (EF) during the growing EF is the fraction of turbulent heat flux partitioned into latent heat, with higher values indicating wetter conditions and lower values indicating drier conditions. We also quantified site aridity using a dryness index (DI), defined as the ratio of cumulative net radiation, expressed as an equivalent water depth, to cumulative precipitation. Finally, we followed \citet{zhan2025} to collect site-level nitrogen and phosphorus availability. The nutrient availability data are obtained from two major sources: in situ measurements or assessments by site principal investigators, which are collected from published literatures (referred to as in situ nutrient data); and global nutrient datasets generated through statistical upscaling, by fusing leaf-level measurements (for example, the TRY dataset), remote sensing observations and climate reanalysis data (referred to as upscaling nutrient data). We determine the nutrient status for each EC site by jointly using both data sources. Details on defining phosphorous and nitrogen limitation is in \citet{zhan2025}.

\subsection*{Estimating leaf- and ecosystem-scale \Vcmaxst{} and \Gone{} from EC measurements}
We estimated \Vcmaxst{} and \Gone{} from ecosystem carbon, water, and energy fluxes using the ensemble one-point framework of \citet{han2026}. This top-down approach assumes big-leaf canopy to extend the 'one-point method'--a fast and effective approach developed for leaf-gas exchange measurements for post hoc estimation of \Vcmaxst{} under saturated irradiance \citep{dekauwe2015}--to ecosystem-scale observations. \citet{han2026} incorporated model uncertainties that arise from the cross-scale implementation of the one-point method using an ensemble framework, showing that the final weighted ensemble averaged \Vcmaxst{} provides a robust estimation. 

\paragraph{Estimating vegetation conductance \Gveg}
The two traits were estimated in successive steps. We first estimated ecosystem conductance ($G_s$) by inverting the Penman--Monteith equation and fitted the simplified ecosystem conductance model \citep{lin2018}:
\begin{equation}
    G_s = G_0 + G_1 \frac{\mathrm{GPP}}{\mathrm{VPD}_l^m},\label{eq:eco_gs}
\end{equation}
where $\mathrm{VPD}_l$ is the vapor pressure deficit at the leaf surface and $m$ is the VPD factor of vegetation conductance (\Gveg). This model partitions \Gs{} into the soil conductance (\Gnot, the intercept) and \Gveg{} (GPP-dependent term). We grouped the data into six SWC quantile bins, and fit \eqnref{eq:eco_gs} within each bin to allow both $G_0$ and \Gone{} to vary with SWC. We modified the SWC binning procedure of \citet{han2026} for global water-stress response analysis: at each site, we defined the critical soil water content (\SWCcrit{}) derived from the relationship between evaporative fraction (EF) and SWC. We set three quantile-based bins for regimes below \SWCcrit{} and above, so that the lower three SWC bins represent water-limited condition and the top three bins represent energy-limited condition.

\paragraph{One-point inversion of \Vcmaxst{} at leaf- and ecosystem-level}
For the one-point inversion, we first inferred intercellular \carbon{} concentration ($C_i$) from atmospheric \carbon{} concentration ($C_a$), GPP, and \Gveg{} using Fick's law. We then inverted the Rubisco-limited photosynthesis equation \citep{farquhar1980b}:
\begin{equation}
    A_n = \Vcmax{} \frac{C_i-\Gamma^*}{C_i+K_c} - R_d,
    \label{eq:rubisco_limited}
\end{equation}
where $A_n$ is net assimilation, $\Gamma^{*}$ is the \carbon{} compensation point in the absence of day respiration, $K_c$ is the carboxylation constant used in the inversion, and $R_d$ is day respiration. We inverted \eqnref{eq:rubisco_limited} to estimate apparent \Vcmax{} and standardized it to 25\degC{} using the estimated canopy temperature and a peaked Arrhenius function \citep{han2026}. Because the inversion uses $C_i$ as a proxy for chloroplastic \carbon{} concentration, changes in apparent \Vcmaxst{} can reflect changes in both biochemical capacity and resistance to \carbon{} diffusion within the mesophyll. We therefore used changes in \Vcmaxst{} and \Gone{} to characterize non-stomatal and stomatal responses to SWC, respectively.

The inversion assumes that canopy photosynthesis is Rubisco-limited under saturating irradiance \citep{dekauwe2015}. To identify light-saturated conditions, we first estimated the daily maximum photosynthetic assimilation rate ($A_{\max}$) by fitting a rectangular hyperbola to $\mathrm{GPP}_{\mathrm{DT}}$ as a function of \SW{} in 4-day moving windows. Within each 7-day rolling window, we defined the irradiance threshold for light saturation as the 5th percentile of \SW{} among half-hourly observations that satisfied $|A_{\max} - \mathrm{GPP}_{\mathrm{DT}}| \leq 0.15A_{\max}$. We retained half-hourly \Vcmaxst{} estimates only when \SW{} exceeded this threshold. We further excluded estimates for which $C_i$ fell below the \carbon{} compensation point ($\Gamma^*$) or $\chi=C_i/C_a$ fell outside the range reported in global leaf carbon isotope measurements \citep{wang2017}. We averaged the filtered half-hourly estimates to obtain daily \Vcmaxst{} using a centered window whose width varied from 1 to 7 days depending on changes in SWC.

To apply the leaf-level one-point inversion to EC measurements, we treated the canopy as a set of identical leaves exchanging carbon and water in parallel under the same environmental conditions \citep{han2026}. We expressed canopy carbon uptake and vegetation conductance per unit leaf area by dividing GPP and \Gveg{} by \LAItrue{}. Because $C_i$ is inferred from the ratio of carbon uptake to conductance ($\mathrm{GPP}/\Gveg{}$), this normalization gives the same $C_i$ at the leaf and ecosystem scales. We then used $\mathrm{GPP}/\LAItrue{}$ and $C_i$ in the leaf-level one-point inversion to estimate \Vcmaxleaf{}. Multiplying this estimate by \LAItrue{} gives the corresponding ecosystem-scale capacity,
\begin{equation}
    \Vcmaxeco = \LAItrue{} \, \Vcmaxleaf{},\label{eq:eco-to-leaf}
\end{equation}
which is identical to the value obtained by applying the one-point inversion directly at the ecosystem scale. The stomatal slope \Gone{} is unchanged by this scaling because both \Gveg{} and the GPP term to which the slope applies are divided by the same leaf area index. Further details of the filtering procedure and the big-leaf formulation are provided in \citet{han2026}.

\paragraph{Ensemble framework for uncertainty quantification}
We used an ensemble to quantify how uncertainty in processing EC measurements and estimating ecosystem quantities propagates into estimates of \Gone{} and \Vcmaxst{} \citep{han2026}. Each ensemble member represented a combination of four methodological choices. First, we considered four treatments of surface energy balance closure. Second, we used two GPP products ( ($\mathrm{GPP}_{\mathrm{DT}}$ and $\mathrm{GPP}_{\mathrm{NT}}$). Third, we represented canopy temperature using air temperature, an aerodynamic estimate, or a radiative estimate. These alternatives account for uncertainty in the temperature used to calculate photosynthetic parameters and standardize \Vcmax{} to 25\degC. Finally, we considered four formulations of vegetation conductance. The individual options are described in \citet{han2026}.

Combining these choices yielded up to 96 ensemble members. To obtain the daily ensemble mean of \Vcmaxst{}, we weighted each member by $\sqrt{n}/\sigma$, where $n$ is the number of retained half-hourly \Vcmaxst{} estimates for that member within the day's averaging window and $\sigma$ is their standard deviation. This gave greater weight to daily estimates supported by more observations and to those with less within-window variability \citep{han2026}. We applied the same daily weights to the corresponding \Gone{} estimates to obtain their weighted ensemble mean.

\subsection*{Standardizing SWC response of \Vcmaxst{} and \Gone}
For the global analysis, we focused on the peak growing season (GS) to remove possible phenological effect. We identified the peak GS from seasonal GPP trajectories or prescribed wet-season months (see \citet{han2026} for details).

To isolate the intrinsic SWC response of \Vcmaxst{} and \Gone{}, we performed nonparametric regression using peak GS data to minimize phenological effects. For each site, \Vcmaxst{} and \Gone{} were normalized by their annual (interannual for \Gone{}) 90$^{\mathrm{th}}$ percentile to allow cross-site comparison.

Soil water content (SWC) was standardized to a unit interval by mapping regime-specific SWC quantiles to $[0,1]$, such that the midpoint (0.5) corresponds to \SWCcrit. The standardized relationships between \Vcmaxst{}–SWC and \Gone{}–SWC were then fitted using LOWESS (locally weighted scatterplot smoothing).

From the fitted curves, we quantified (i) the strength of regulation as the difference between maximum and minimum values, and (ii) the direction of regulation, defined as downregulation or upregulation with decreasing SWC. A site was classified as exhibiting 'no response' of trait X if the range (max–min) was less than 10\% of the site-mean normalized X.

\subsection*{Quantifying the combined response of \Gveg{} to soil drying}
For each site, we estimated how changes in \Gone{}, \Vcmaxst{}, and $\X=C_i/C_a$ jointly affect \Gveg{} as SWC declines from the wettest to the driest bin during the peak GS. In the conductance model, $\Gveg{}=\Gone{}\,\mathrm{GPP}/\VPDl{}^m$, \Gone{} scales conductance directly, whereas \Vcmaxeco{} and $\X$ affect conductance through GPP. For each variable $X \in \{\Gone{},\Vcmaxst{},\X\}$, we calculated the signed fractional change from its fitted LOWESS response as $\Delta_X=(\hat{X}_{\mathrm{dry}}-\hat{X}_{\mathrm{wet}})/\hat{X}_{\mathrm{wet}}$, where $\hat{X}_{\mathrm{wet}}$ and $\hat{X}_{\mathrm{dry}}$ are the fitted values in the wettest and driest SWC bins, respectively. Same standardization described in previous section is applied for \X.

To evaluate these changes under a common set of environmental conditions, we held atmospheric \carbon{} concentration ($C_a$), canopy temperature (used $T_c=T_a$), and \VPDl{} at their site-specific peak GS means and held the VPD exponent $m$ fixed to 0.5. Substituting $C_i=\X C_a$ into the Rubisco-limited photosynthesis equation (\eqnref{eq:rubisco_limited}) gives the dependence of assimilation on \X{} at the reference temperature and \carbon{} concentration. For this comparison, we approximated the ratio of day respiration to carboxylation capacity as 0.015 at the reference canopy temperature. Under this approximation, GPP is proportional to $\Vcmaxst{}\,Q(\X)$, where
\begin{equation}
    Q(\X)
    = \frac{\overline{C}_a\X-\Gamma^*(\overline{T}_c)}
           {\overline{C}_a\X+K_c(\overline{T}_c)}
      - 0.015.
\end{equation}
Overbars denote site-specific peak GS means. We used $\overline{\X}$ as the reference value and applied the fitted wet-to-dry change to obtain $\overline{\X}(1+\Delta_\X)$. The combined fractional change in \Gveg{} was therefore
\begin{equation}
    \Delta_{\Gveg}
    =
    (1+\Delta_{G_1})
    (1+\Delta_{V_{\mathrm{cmax25}}})
    \frac{Q\!\left(\overline{\X}(1+\Delta_\X)\right)}
         {Q(\overline{\X})}
    - 1.
    \label{eq:Gveg_drought_response}
\end{equation}
Negative values indicate a decline in \Gveg{} from wet to dry conditions at the site's reference temperature, \carbon{} concentration, and VPD.

% Complete the paper-specific statements when the author list and release details are confirmed.
% \section*{Acknowledgments}
% \section*{Competing interests}
% \section*{Author contributions}
% \section*{Data availability}
\clearpage
\bibliographystyle{cas-model2-names}
\bibliography{references}
\end{document}

\let\WriteBookmarks\relax
\setlength{\emergencystretch}{2em}
\hypersetup{pdfauthor={Jisu Han, Weiwei Zhan, and Pierre Gentine},pdftitle={Global variation in ecosystem-scale stomatal and non-stomatal responses to soil drying (Supplementary Information)}}
\def\floatpagepagefraction{1}
\def\textpagefraction{.001}
\shorttitle{Stomatal or non-stomatal? Global ecosystem responses to soil water stress}
\shortauthors{J. Han et al.}

\doublespacing
%\linenumbers
{\Large\textbf{Supplementary Information}}\par
\medskip
\noindent{\large Global variation in ecosystem-scale stomatal and non-stomatal responses to soil drying}\par
\noindent Jisu Han, Weiwei Zhan, and Pierre Gentine
% Reset and redefine numbering
\setcounter{section}{0}
\renewcommand{\thesection}{S\arabic{section}}

\setcounter{figure}{0}
\setcounter{table}{0}
\setcounter{equation}{0}

\renewcommand{\thefigure}{S\arabic{figure}}
\renewcommand{\thetable}{S\arabic{table}}
\renewcommand{\theequation}{S\arabic{equation}}
\renewcommand{\floatpagefraction}{0.5}
\renewcommand{\textfraction}{0.05}

\section{Supplementary figures}

\begin{figure}[pos=htbp]
    \centering
    \includegraphics[width=0.8\linewidth,keepaspectratio]{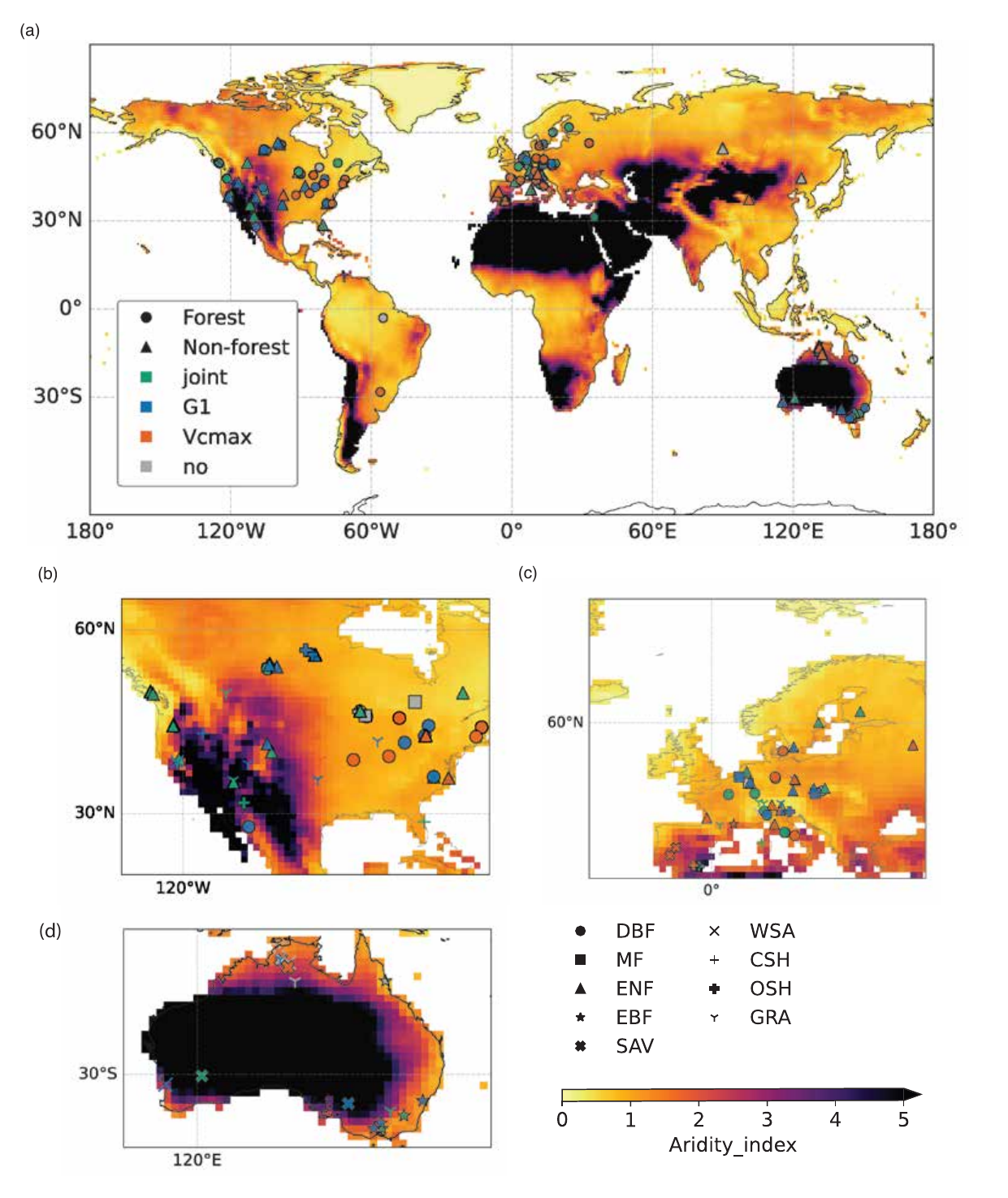}
    \caption{Global distribution of the 134 study sites overlaid on the dryness index (DI = $R_{\mathrm{net}}/P$). Marker color indicates the leaf-level SWC response strategy (gray: no downregulation, blue: \Gone{}-only response, orange: \Vcmaxst{}-only response, and green: joint response), while marker shape distinguishes vegetation type. (a) Global map, where marker shape separates tree and non-tree sites. (b–d) Regional zoom-in views with marker shape indicating plant functional types (PFTs): (b) North America, (c) Europe, and (d) Australia.}
    \label{fig:leaf_global_map_in_DI}
\end{figure}

\begin{figure}[pos=htbp]
    \centering
    \includegraphics[width=0.8\linewidth,keepaspectratio]{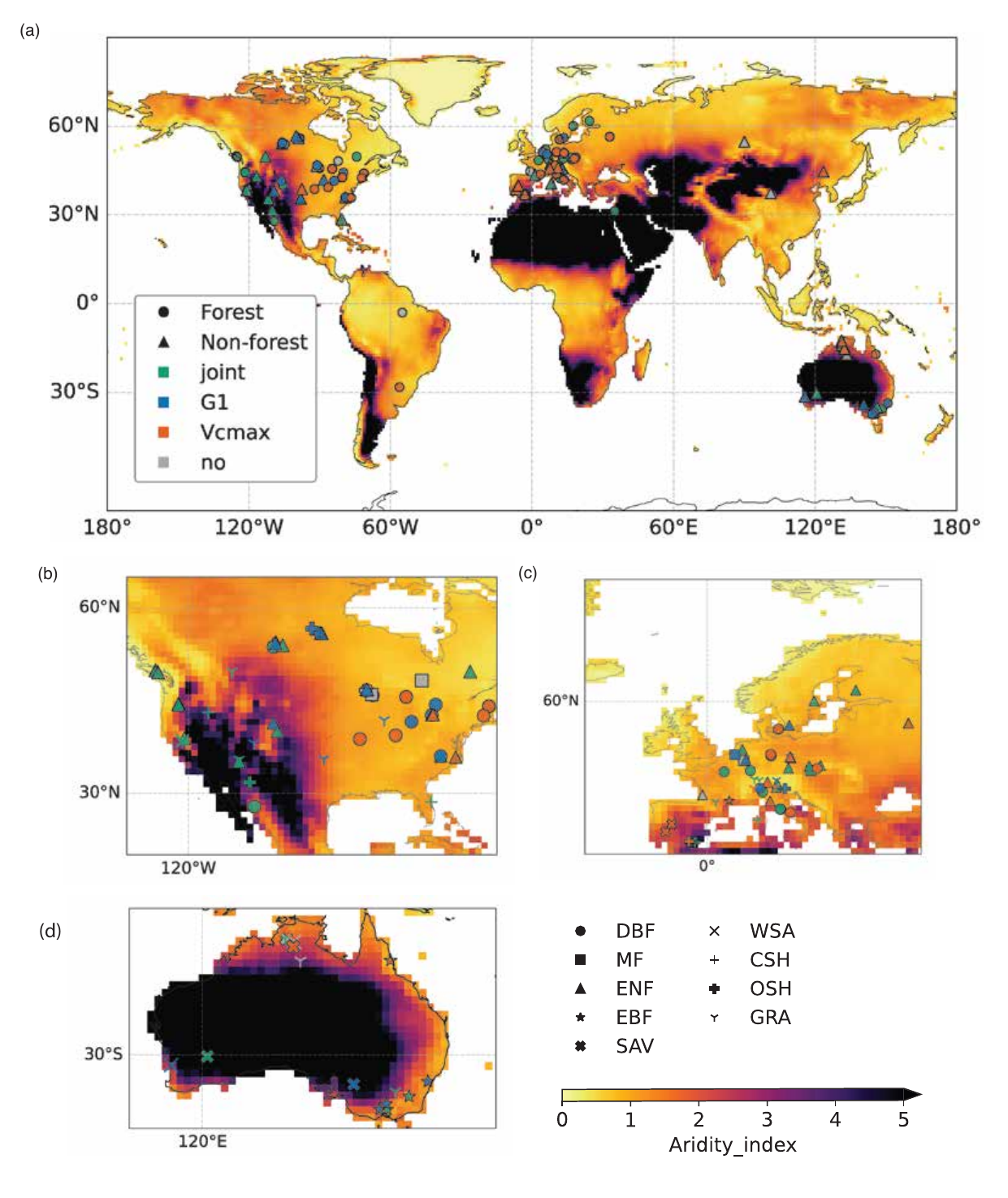}
    \caption{Global distribution of the 134 study sites overlaid on the dryness index (DI = $R_{\mathrm{net}}/P$). Marker color indicates the ecosystem-level SWC response strategy (gray: no response, blue: \Gone{}-only response, orange: \Vcmaxst{}-only response, and green: joint response), while marker shape distinguishes vegetation type. (a) Global map, where marker shape separates tree and non-tree sites. (b–d) Regional zoom-in views with marker shape indicating plant functional types (PFTs): (b) North America, (c) Europe, and (d) Australia.}
    \label{fig:eco_global_map_in_DI}
\end{figure}

\begin{figure}[pos=htbp]
    \centering
    \includegraphics[width=1\linewidth,keepaspectratio]{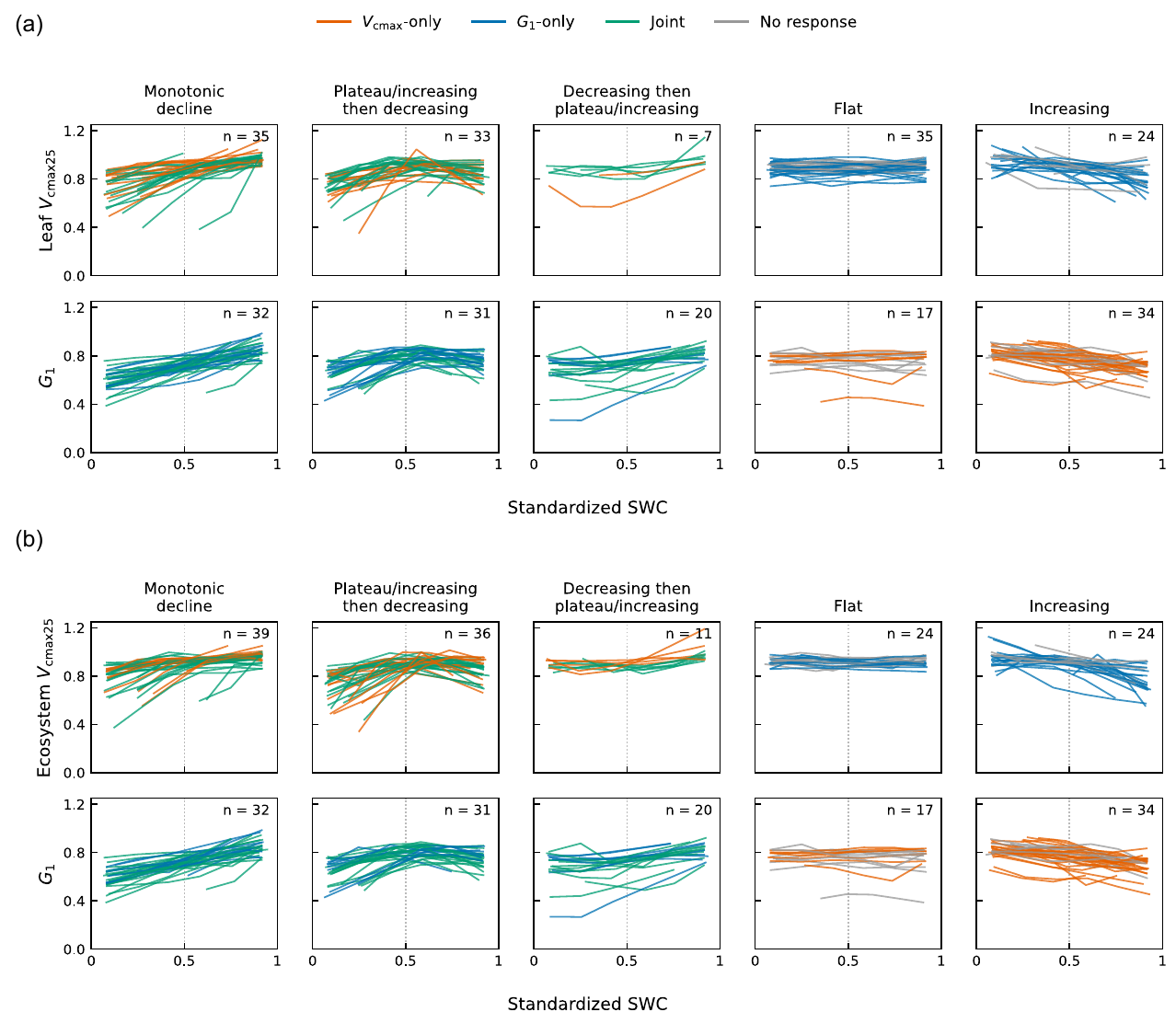}
    \caption{\textbf{Site-level response patterns of \Vcmaxst{} and \Gone{} to soil drying.} Panels show responses at the (a) leaf-level and (b) ecosystem-level, with normalized \Vcmaxst{} in the upper row and \Gone{} in the lower row of each panel. Each curve represents one site. Columns distinguish five patterns as the standardized soil water content (SWC) decreases from right to left: monotonic decline, plateau or increase followed by decline, decline followed by a plateau or increase, flat, and increasing. Colors denote the response class at the corresponding scale (\Vcmaxst{}-only, orange; \Gone{}-only, blue; joint, green; no response, gray). The same \Gone{} curves appear in both panels, colored by the site classification at each scale. Dotted lines mark a standardized SWC of 0.5 corresponds to a critical SWC that defines water-limited (SWC $\leq$ 0.5) and energy-limited (SWC > 0.5) regimes, and $n$ is the number of sites in each group.}
    \label{fig:swc_response_curves}
\end{figure}

\begin{figure}[pos=htbp]
    \centering
    \includegraphics[width=1\linewidth,keepaspectratio]{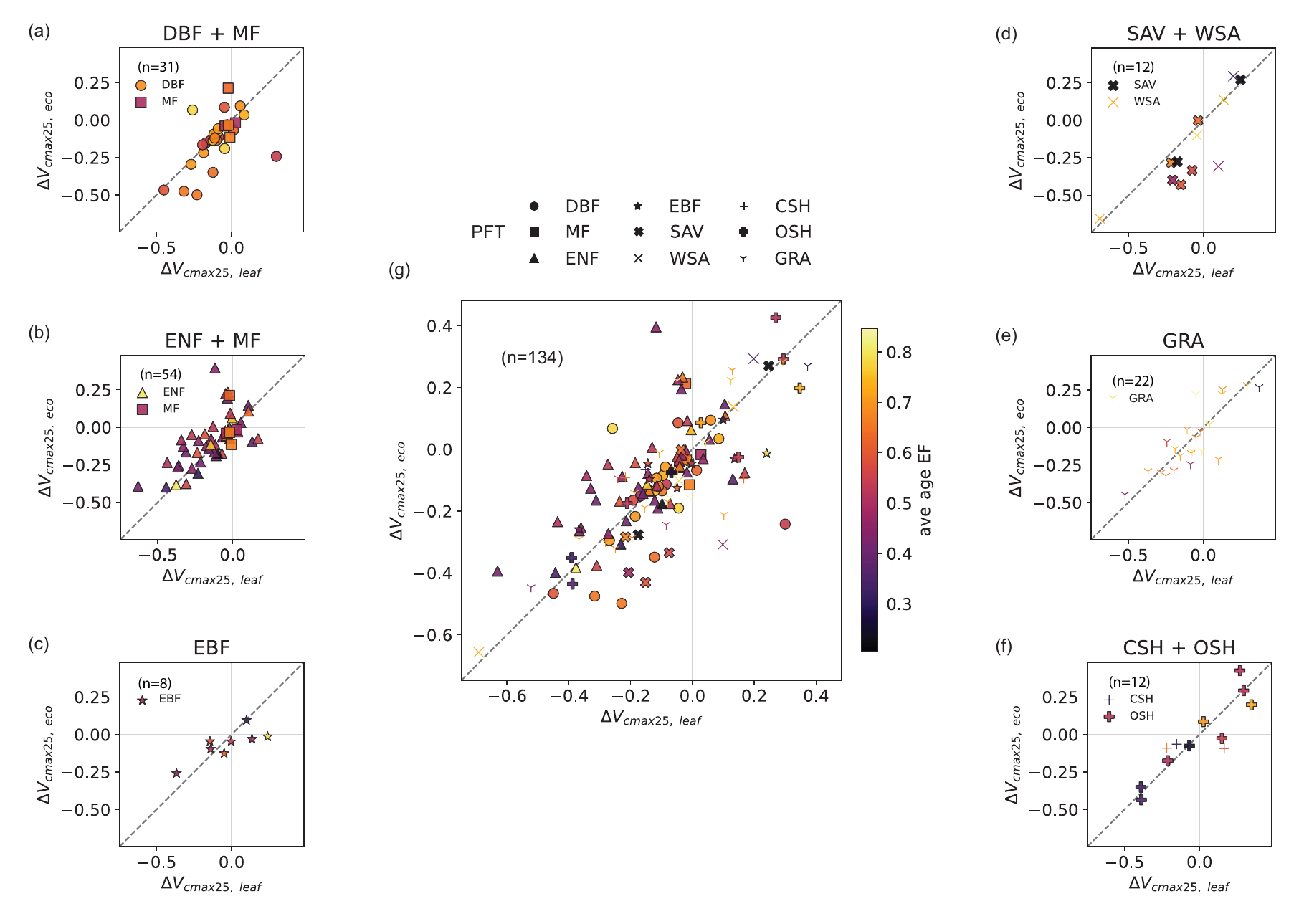}
    \caption{\textbf{Leaf- and ecosystem-level changes in \Vcmaxst{} with soil drying across plant functional types.} Each point represents one site and pairs the change in normalized \Vcmaxleaf{} (horizontal axis) with the corresponding change in \Vcmaxeco{} (vertical axis). Negative values indicate downregulation with soil drying. Panels show (a) deciduous broadleaf (DBF) and mixed forests (MF), (b) evergreen needleleaf (ENF) and mixed forests (MF), (c) evergreen broadleaf forests (EBF), (d) savannas (SAV) and woody savannas (WSA), (e) grasslands (GRA), (f) closed and open shrublands (CSH, OSH), and (g) all 134 sites. The five mixed-forest sites appear in both (a) and (b) and are counted once in (g). Symbols denote plant functional type, and color indicates site-mean growing-season evaporative fraction (EF).}
    \label{fig:leaf_to_eco_Vcmax}
\end{figure}

\begin{figure}[pos=htbp]
    \centering
    \includegraphics[width=0.9\linewidth,height=0.72\textheight,keepaspectratio]{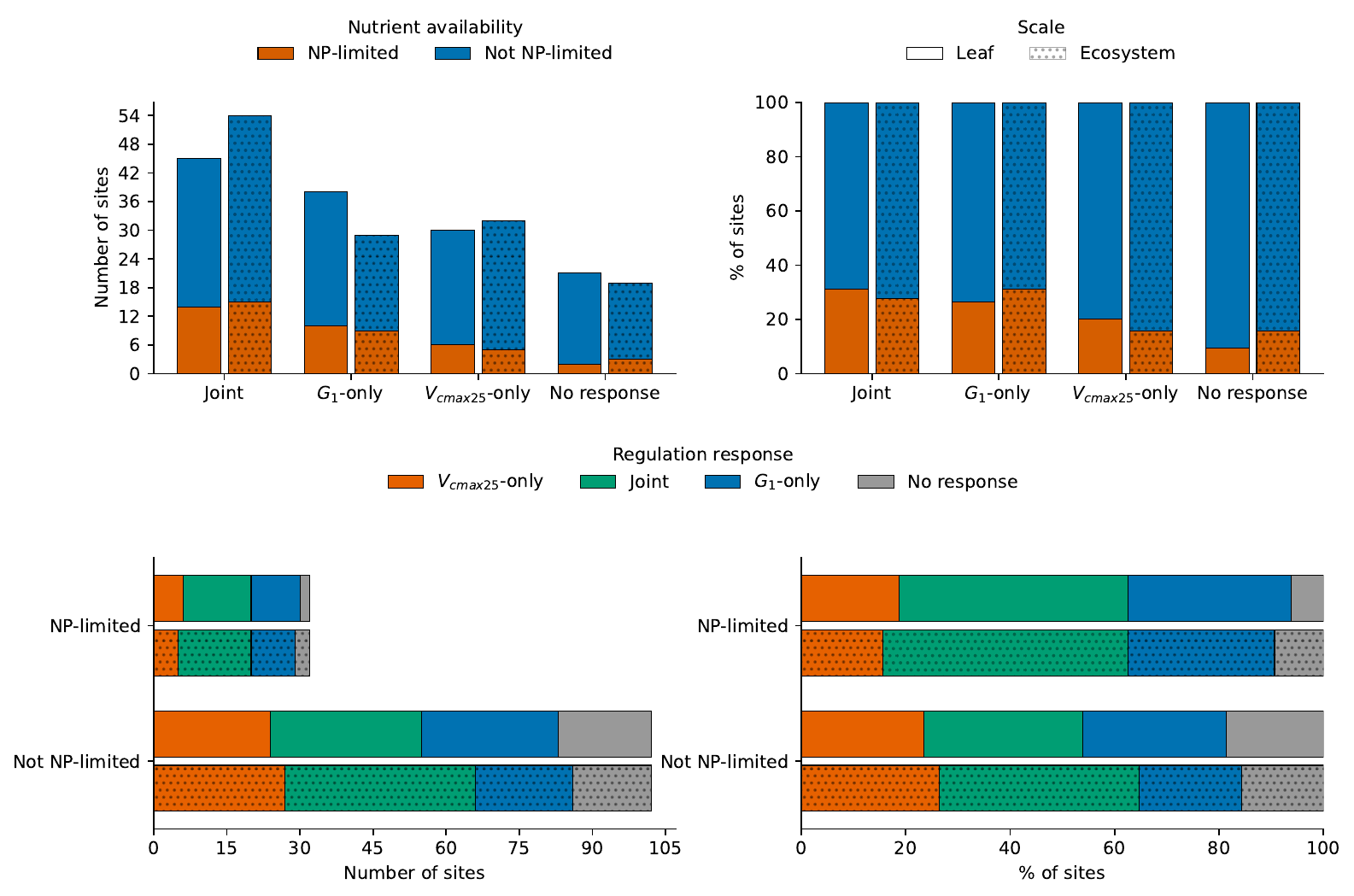}
    \caption{Leaf-level SWC response group explained by site-level nitrogen and phosphorus limitation.}
    \caption{\textbf{Distribution of leaf- and ecosystem-scale soil water content (SWC) response classes in relation to site nutrient limitation.} (a) The number (left) and percentage (right) of sites classified as NP-limited (orange) or not NP-limited (blue) within each SWC response class. (b) The number (left) and percentage (right) of sites in each SWC response class within each nutrient category. Colors in the lower panels denote \Vcmaxst{}-only downregulation (orange), \Gone{}-only downregulation (blue), joint downregulation (green), and no response (gray). Solid and stippled bars denote leaf- and ecosystem-scale classifications, respectively.}
    \label{fig:nutrient_availability}
\end{figure}

\clearpage
\section{Supplementary table}

\begingroup
\footnotesize
\setlength{\tabcolsep}{2pt}
\renewcommand{\arraystretch}{1.1}
\setlength{\LTcapwidth}{\linewidth}
\begin{longtable}{>{\raggedright\arraybackslash}m{1.4cm} >{\centering\arraybackslash}m{1.2cm} >{\centering\arraybackslash}m{1.2cm} >{\centering\arraybackslash}m{1.2cm} >{\raggedright\arraybackslash}m{2.1cm} >{\raggedright\arraybackslash}m{2.1cm} >{\raggedright\arraybackslash}m{2.5cm} >{\centering\arraybackslash}m{1.3cm} >{\centering\arraybackslash}m{1.3cm}}

\caption[Eddy covariance sites]{The 134 eddy covariance (EC) sites used in the analysis. Latitude and longitude are in decimal degrees. PFT is plant functional type. EC sources are FLUXNET2015 (FLUXNET), the AmeriFlux FLUXNET product (AmeriFlux), the AmeriFlux BASE product (BASE), the Integrated Carbon Observation System (ICOS), and OzFlux. Soil water content (SWC) comes from tower measurements (in situ) or a bucket model (model). Growing season (GS) methods use a logistic fit, a gross primary production (GPP) threshold, or a prescribed season. $\mathrm{SWC}_{\mathrm{crit}}$ is the critical soil water content estimated from the relationship between evaporative fraction (EF) and SWC. RMSE is the root mean square error of the EF fit. A dash indicates that the analysis retained no threshold for that site.}\label{tab:natee-sites}\\
\hline
Site & Lat & Lon & PFT & EC source & SWC source & GS method & $\mathrm{SWC}_{\mathrm{crit}}$ & RMSE \\
\hline
\endfirsthead
\multicolumn{9}{l}{\tablename~\thetable\ (continued)}\\
\hline
Site & Lat & Lon & PFT & EC source & SWC source & GS method & $\mathrm{SWC}_{\mathrm{crit}}$ & RMSE \\
\hline
\endhead
\hline
\endfoot
\hline
\endlastfoot
AR-Vir & -28.24 & -56.19 & ENF & FLUXNET & model & prescribed season & --- & --- \\
AT-Neu & 47.12 & 11.32 & GRA & FLUXNET & in situ & GPP threshold & --- & --- \\
AU-Ade & -13.08 & 131.12 & WSA & FLUXNET & in situ & GPP threshold & --- & --- \\
AU-Cpr & -34.00 & 140.59 & SAV & OzFlux & in situ & GPP threshold & --- & --- \\
AU-Cum & -33.62 & 150.72 & EBF & OzFlux & in situ & prescribed season & 0.167 & 0.010 \\
AU-DaP & -14.06 & 131.32 & GRA & FLUXNET & in situ & GPP threshold & --- & --- \\
AU-DaS & -14.16 & 131.39 & SAV & FLUXNET & in situ & GPP threshold & 0.038 & 0.006 \\
AU-Dry & -15.26 & 132.37 & SAV & FLUXNET & in situ & GPP threshold & 0.062 & 0.004 \\
AU-GWW & -30.19 & 120.65 & SAV & OzFlux & in situ & GPP threshold & 0.286 & 0.006 \\
AU-Gin & -31.38 & 115.71 & WSA & OzFlux & in situ & GPP threshold & 0.042 & 0.006 \\
AU-How & -12.49 & 131.15 & WSA & FLUXNET & in situ & GPP threshold & 0.125 & 0.005 \\
AU-RDF & -14.56 & 132.48 & WSA & FLUXNET & in situ & GPP threshold & --- & --- \\
AU-Rob & -17.12 & 145.63 & EBF & FLUXNET & in situ & prescribed season & --- & --- \\
AU-Stp & -17.15 & 133.35 & GRA & FLUXNET & in situ & GPP threshold & --- & --- \\
AU-Tum & -35.66 & 148.15 & EBF & FLUXNET & in situ & logistic & --- & --- \\
AU-Wac & -37.43 & 145.19 & EBF & FLUXNET & in situ & logistic & --- & --- \\
AU-Whr & -36.67 & 145.03 & EBF & OzFlux & in situ & logistic & 0.247 & 0.009 \\
AU-Wom & -37.42 & 144.09 & EBF & OzFlux & in situ & logistic & 0.142 & 0.017 \\
AU-Ync & -34.99 & 146.29 & GRA & FLUXNET & in situ & GPP threshold & 0.091 & 0.007 \\
BE-Bra & 51.31 & 4.52 & MF & FLUXNET & model & logistic & --- & --- \\
BE-Vie & 50.30 & 6.00 & MF & FLUXNET & in situ & logistic & --- & --- \\
BR-Sa3 & -3.02 & -54.97 & EBF & FLUXNET & model & prescribed season & 0.029 & 0.001 \\
CA-Ca1 & 49.87 & -125.33 & ENF & BASE & in situ & logistic & 0.108 & 0.005 \\
CA-Ca2 & 49.87 & -125.29 & ENF & BASE & in situ & logistic & 0.071 & 0.008 \\
CA-Ca3 & 49.53 & -124.90 & ENF & BASE & in situ & logistic & 0.110 & 0.006 \\
CA-Cbo & 44.32 & -79.93 & DBF & AmeriFlux & in situ & logistic & --- & --- \\
CA-Gro & 48.22 & -82.16 & MF & FLUXNET & in situ & logistic & --- & --- \\
CA-Let & 49.71 & -112.94 & GRA & BASE & in situ & GPP threshold & 0.366 & 0.014 \\
CA-Man & 55.88 & -98.48 & ENF & FLUXNET & model & logistic & --- & --- \\
CA-NS1 & 55.88 & -98.48 & ENF & FLUXNET & in situ & logistic & --- & --- \\
CA-NS2 & 55.91 & -98.52 & ENF & FLUXNET & model & logistic & --- & --- \\
CA-NS3 & 55.91 & -98.38 & ENF & FLUXNET & in situ & logistic & --- & --- \\
CA-NS4 & 55.91 & -98.38 & ENF & FLUXNET & model & logistic & --- & --- \\
CA-NS5 & 55.86 & -98.48 & ENF & FLUXNET & model & logistic & --- & --- \\
CA-NS6 & 55.92 & -98.96 & OSH & BASE & in situ & GPP threshold & --- & --- \\
CA-NS7 & 56.64 & -99.95 & OSH & FLUXNET & in situ & GPP threshold & --- & --- \\
CA-Oas & 53.63 & -106.20 & DBF & FLUXNET & in situ & logistic & --- & --- \\
CA-Ojp & 53.92 & -104.69 & ENF & BASE & in situ & logistic & --- & --- \\
CA-Qfo & 49.69 & -74.34 & ENF & BASE & model & logistic & --- & --- \\
CA-SF1 & 54.48 & -105.82 & ENF & FLUXNET & in situ & logistic & --- & --- \\
CA-SF2 & 54.25 & -105.88 & ENF & BASE & in situ & logistic & --- & --- \\
CA-SF3 & 54.09 & -106.01 & OSH & FLUXNET & in situ & GPP threshold & --- & --- \\
CA-TP1 & 42.66 & -80.56 & ENF & BASE & in situ & logistic & 0.101 & 0.020 \\
CA-TP2 & 42.77 & -80.46 & ENF & FLUXNET & in situ & logistic & --- & --- \\
CA-TP3 & 42.71 & -80.35 & ENF & BASE & in situ & logistic & 0.073 & 0.021 \\
CA-TP4 & 42.71 & -80.36 & ENF & FLUXNET & in situ & logistic & --- & --- \\
CA-TPD & 42.64 & -80.56 & DBF & AmeriFlux & in situ & logistic & --- & --- \\
CH-Dav & 46.82 & 9.86 & ENF & FLUXNET & model & logistic & --- & --- \\
CH-Fru & 47.12 & 8.54 & GRA & FLUXNET & in situ & GPP threshold & 0.227 & 0.005 \\
CH-Oe1 & 47.29 & 7.73 & GRA & FLUXNET & in situ & GPP threshold & --- & --- \\
CN-Cng & 44.59 & 123.51 & GRA & FLUXNET & model & GPP threshold & 0.256 & 0.002 \\
CN-HaM & 37.37 & 101.18 & GRA & FLUXNET & in situ & GPP threshold & --- & --- \\
CZ-BK1 & 49.50 & 18.54 & ENF & FLUXNET & in situ & logistic & --- & --- \\
CZ-Lnz & 48.68 & 16.95 & MF & ICOS & in situ & logistic & --- & --- \\
CZ-RAJ & 49.44 & 16.70 & ENF & ICOS & in situ & logistic & --- & --- \\
CZ-Stn & 49.04 & 17.97 & DBF & ICOS & in situ & logistic & 0.340 & 0.007 \\
DE-Gri & 50.95 & 13.51 & GRA & FLUXNET & in situ & GPP threshold & 0.239 & 0.010 \\
DE-Hai & 51.08 & 10.45 & DBF & FLUXNET & in situ & logistic & 0.256 & 0.012 \\
DE-Lkb & 49.10 & 13.30 & ENF & FLUXNET & in situ & logistic & --- & --- \\
DE-Lnf & 51.33 & 10.37 & DBF & FLUXNET & in situ & logistic & 0.181 & 0.005 \\
DE-Obe & 50.79 & 13.72 & ENF & FLUXNET & in situ & logistic & --- & --- \\
DE-RuW & 50.50 & 6.33 & ENF & ICOS & in situ & logistic & --- & --- \\
DE-Tha & 50.96 & 13.57 & ENF & FLUXNET & in situ & logistic & 0.094 & 0.010 \\
DK-Sor & 55.49 & 11.64 & DBF & FLUXNET & model & logistic & 0.381 & 0.009 \\
ES-Abr & 38.70 & -6.79 & SAV & ICOS & in situ & GPP threshold & 0.223 & 0.007 \\
ES-Agu & 36.94 & -2.03 & OSH & ICOS & in situ & GPP threshold & 0.148 & 0.008 \\
ES-LJu & 36.93 & -2.75 & OSH & FLUXNET & in situ & GPP threshold & 0.263 & 0.006 \\
ES-LM1 & 39.94 & -5.78 & SAV & ICOS & in situ & GPP threshold & 0.117 & 0.008 \\
ES-LM2 & 39.93 & -5.78 & SAV & ICOS & in situ & GPP threshold & 0.134 & 0.006 \\
ES-LgS & 37.10 & -2.97 & OSH & FLUXNET & model & GPP threshold & 0.481 & 0.003 \\
FI-Hyy & 61.85 & 24.29 & ENF & FLUXNET & in situ & GPP threshold & 0.217 & 0.005 \\
FR-Fon & 48.48 & 2.78 & DBF & FLUXNET & model & logistic & --- & --- \\
FR-Hes & 48.67 & 7.06 & DBF & ICOS & in situ & logistic & 0.100 & 0.014 \\
FR-LBr & 44.72 & -0.77 & ENF & FLUXNET & model & logistic & --- & --- \\
FR-Pue & 43.74 & 3.60 & EBF & FLUXNET & model & GPP threshold & 0.850 & 0.014 \\
FR-Tou & 43.57 & 1.37 & GRA & ICOS & in situ & GPP threshold & 0.143 & 0.009 \\
IL-Yat & 31.35 & 35.05 & ENF & ICOS & in situ & GPP threshold & --- & --- \\
IT-CA1 & 42.38 & 12.03 & DBF & FLUXNET & in situ & logistic & 0.347 & 0.014 \\
IT-Col & 41.85 & 13.59 & DBF & FLUXNET & model & logistic & --- & --- \\
IT-Isp & 45.81 & 8.63 & DBF & FLUXNET & in situ & logistic & --- & --- \\
IT-Lav & 45.96 & 11.28 & ENF & FLUXNET & model & logistic & 0.889 & 0.005 \\
IT-Lsn & 45.74 & 12.75 & OSH & ICOS & in situ & GPP threshold & 0.308 & 0.002 \\
IT-MBo & 46.01 & 11.05 & GRA & FLUXNET & model & GPP threshold & --- & --- \\
IT-Noe & 40.61 & 8.15 & CSH & FLUXNET & in situ & GPP threshold & 0.233 & 0.005 \\
IT-PT1 & 45.20 & 9.06 & DBF & FLUXNET & in situ & logistic & 0.193 & 0.010 \\
IT-Ren & 46.59 & 11.43 & ENF & FLUXNET & in situ & logistic & --- & --- \\
IT-Ro2 & 42.39 & 11.92 & DBF & FLUXNET & in situ & logistic & 0.146 & 0.032 \\
IT-SRo & 43.73 & 10.28 & ENF & FLUXNET & model & logistic & 0.865 & 0.008 \\
IT-Tor & 45.84 & 7.58 & GRA & FLUXNET & in situ & GPP threshold & --- & --- \\
MX-Tes & 27.84 & -109.30 & DBF & AmeriFlux & in situ & GPP threshold & 0.649 & 0.037 \\
NL-Loo & 52.17 & 5.74 & ENF & FLUXNET & in situ & logistic & 0.042 & 0.008 \\
RU-Fy2 & 56.45 & 32.90 & ENF & ICOS & in situ & logistic & --- & --- \\
RU-Fyo & 56.46 & 32.92 & ENF & FLUXNET & model & logistic & 0.754 & 0.014 \\
RU-Ha1 & 54.73 & 90.00 & GRA & FLUXNET & in situ & GPP threshold & --- & --- \\
SE-Htm & 56.10 & 13.42 & ENF & ICOS & in situ & logistic & --- & --- \\
SE-Nor & 60.09 & 17.48 & ENF & ICOS & in situ & logistic & 0.084 & 0.008 \\
US-ARb & 35.55 & -98.04 & GRA & FLUXNET & in situ & GPP threshold & --- & --- \\
US-ARc & 35.55 & -98.04 & GRA & FLUXNET & in situ & GPP threshold & 0.201 & 0.009 \\
US-Bar & 44.06 & -71.29 & DBF & BASE & in situ & logistic & --- & --- \\
US-Blo & 38.90 & -120.63 & ENF & FLUXNET & in situ & logistic & --- & --- \\
US-Cop & 38.09 & -109.39 & GRA & FLUXNET & in situ & GPP threshold & --- & --- \\
US-Dk1 & 35.97 & -79.09 & GRA & BASE & in situ & GPP threshold & 0.197 & 0.009 \\
US-Dk2 & 35.97 & -79.10 & DBF & BASE & in situ & logistic & 0.259 & 0.014 \\
US-Dk3 & 35.98 & -79.09 & ENF & BASE & in situ & logistic & 0.210 & 0.007 \\
US-Fmf & 35.14 & -111.73 & ENF & BASE & in situ & logistic & 0.294 & 0.012 \\
US-Fuf & 35.09 & -111.76 & ENF & BASE & in situ & logistic & 0.197 & 0.003 \\
US-Fwf & 35.45 & -111.77 & GRA & BASE & in situ & GPP threshold & --- & --- \\
US-GLE & 41.37 & -106.24 & ENF & AmeriFlux & in situ & logistic & --- & --- \\
US-Ha1 & 42.54 & -72.17 & DBF & FLUXNET & model & logistic & 0.430 & 0.011 \\
US-IB2 & 41.84 & -88.24 & GRA & FLUXNET & in situ & GPP threshold & 0.149 & 0.005 \\
US-KLS & 38.77 & -97.57 & GRA & AmeriFlux & in situ & GPP threshold & --- & --- \\
US-KS2 & 28.61 & -80.67 & CSH & FLUXNET & in situ & logistic & 0.039 & 0.008 \\
US-MMS & 39.32 & -86.41 & DBF & AmeriFlux & in situ & logistic & 0.330 & 0.008 \\
US-MOz & 38.74 & -92.20 & DBF & AmeriFlux & in situ & logistic & 0.326 & 0.020 \\
US-Me1 & 44.58 & -121.50 & ENF & FLUXNET & model & prescribed season & 0.040 & 0.001 \\
US-Me2 & 44.45 & -121.56 & ENF & AmeriFlux & in situ & logistic & 0.111 & 0.009 \\
US-Me3 & 44.32 & -121.61 & ENF & FLUXNET & in situ & logistic & 0.075 & 0.006 \\
US-Me6 & 44.32 & -121.61 & ENF & BASE & in situ & logistic & 0.099 & 0.011 \\
US-NC2 & 35.80 & -76.67 & ENF & BASE & in situ & logistic & 0.132 & 0.006 \\
US-NR1 & 40.03 & -105.55 & ENF & BASE & in situ & logistic & 0.093 & 0.007 \\
US-Oho & 41.55 & -83.84 & DBF & FLUXNET & in situ & logistic & --- & --- \\
US-PFa & 45.95 & -90.27 & MF & FLUXNET & model & logistic & 0.223 & 0.012 \\
US-Rms & 43.06 & -116.75 & CSH & AmeriFlux & in situ & GPP threshold & 0.069 & 0.010 \\
US-Ton & 38.43 & -120.97 & WSA & FLUXNET & in situ & GPP threshold & 0.147 & 0.010 \\
US-UMB & 45.56 & -84.71 & DBF & FLUXNET & model & logistic & 0.569 & 0.012 \\
US-UMd & 45.56 & -84.70 & DBF & FLUXNET & in situ & logistic & --- & --- \\
US-Var & 38.41 & -120.95 & GRA & BASE & in situ & GPP threshold & 0.107 & 0.018 \\
US-WCr & 45.81 & -90.08 & DBF & FLUXNET & in situ & logistic & --- & --- \\
US-Whs & 31.74 & -110.05 & OSH & BASE & in situ & GPP threshold & 0.086 & 0.011 \\
US-Wi3 & 46.63 & -91.10 & DBF & FLUXNET & model & logistic & --- & --- \\
US-Wi4 & 46.74 & -91.17 & ENF & FLUXNET & model & logistic & --- & --- \\
US-Wi6 & 46.62 & -91.30 & OSH & FLUXNET & model & logistic & --- & --- \\
US-Wi9 & 46.74 & -91.07 & ENF & FLUXNET & model & prescribed season & --- & --- \\
US-xBR & 44.06 & -71.29 & DBF & AmeriFlux & in situ & logistic & --- & --- \\
\end{longtable}
\endgroup

% \clearpage
% \bibliographystyle{cas-model2-names}
% \bibliography{references}